\documentclass[aps,prc,reprint,amsmath,amssymb,longbibliography,floatfix]{revtex4-2}
\usepackage[T1]{fontenc}
\usepackage{CJK}
\usepackage{graphicx,bm,xcolor}
\usepackage[colorlinks=true,linkcolor=blue!55!black,citecolor=blue!55!black,urlcolor=blue!55!black]{hyperref}
\hypersetup{pdftitle={First-order dissolution of quartet condensation by Pauli blocking at finite temperature},pdfauthor={Yixin Guo}}

\newcommand{\rmd}{{\rm d}}
\newcommand{\Nfac}{\mathcal{N}}
\newcommand{\Ffour}{\mathcal{F}_4}

\begin{document}

\title{First-order dissolution of quartet condensation by Pauli blocking at finite temperature}
\author{Yixin Guo (\begin{CJK}{UTF8}{ipxm}郭一昕\end{CJK})}
\email[Contact author: ]{yixin.guo@riken.jp}
\affiliation{RIKEN Nishina Center for Accelerator-Based Science, Wako 351-0198, Japan}
\date{\today}

\begin{abstract}
We theoretically investigate whether a uniform quartet condensate disappears continuously as the chemical potential $\mu$ increases at fixed temperature $T$.
For a separable four-body attraction, we expand the grand potential to fourth order in the quartet order parameter within the static Hubbard--Stratonovich mean-field approximation.
On the four-body Thouless line, the quadratic coefficient vanishes and a negative quartic coefficient $b$ rules out a continuous transition.
We derive $b$ from one-fermion and pair exchange between two quartets and verify the exchange factors by exact diagonalization of few-level Hamiltonians.
In a one-dimensional four-component Fermi gas and in three-dimensional symmetric nuclear matter, pair exchange can make $b$ negative even when the one-fermion terms sum to a positive value.
In symmetric nuclear matter, we use a four-body interaction whose strength and range are fitted to the binding energy and point-matter radius $r_\alpha$ of the $\alpha$ particle in vacuum.
For $r_\alpha=1.45$~fm, the one-fermion contribution changes sign on the Thouless line at $(\mu,T)\simeq(0.20,3.64)$~MeV.
Including pair exchange shifts the zero of $b$ to $(\mu,T)\simeq(-4.66,3.47)$~MeV.
On the dilute side of this zero, $b>0$ allows a continuous onset of quartet condensation.
For all three radii studied ($1.30$, $1.45$, and $1.676$~fm), $b$ becomes negative before the temperature reaches its maximum along the Thouless line and remains negative on the descending branch down to $T=0.25$~MeV.
The segment with $b<0$ is the normal spinodal.
In this regime, mean-field theory predicts first-order dissolution by Pauli blocking.
\end{abstract}
\maketitle

\section{Introduction}\label{sec:intro}

At low density, two protons and two neutrons can form an $\alpha$-like quartet. The Hoyle state in $^{12}$C has been interpreted as a dilute system of three $\alpha$ particles predominantly occupying the same $0S$ orbital~\cite{Tohsaki2001Phys.Rev.Lett.87.192501,SCHUCK2007285}. Experimental evidence for $\alpha$ clusters at the surface of neutron-rich nuclei has also been obtained from knockout reactions~\cite{Tanaka2021Science.371.260}. Symmetric nuclear matter provides a simple setting for studying the density dependence of quartet condensation. As the density increases, surrounding nucleons block states available to the four constituents, reducing the binding of the $\alpha$ particle and restricting the density range for condensation~\cite{Roepke1998Phys.Rev.Lett.80.3177--3180,Typel2010Phys.Rev.C81.015803,Sogo2009Phys.Rev.C79.051301,Sogo2010Phys.Rev.C81.064310,schuck2012quartetting}.

The four-body Thouless criterion has been used to locate the instability of normal nuclear matter toward quartet condensation~\cite{Roepke1998Phys.Rev.Lett.80.3177--3180,Sogo2009Phys.Rev.C79.051301}. In the condensed phase, the quartet contribution to the nucleon self-energy involves the propagator of the other three nucleons~\cite{Sogo2010Phys.Rev.C81.064310,schuck2012quartetting}. Related descriptions include the quartet condensation model~\cite{FLOWERS1963586,Sandulescu2012Phys.Rev.C85.061303} and the quartet Bardeen--Cooper--Schrieffer (BCS) theory developed for finite nuclei and extended systems~\cite{Sen'kov2011Phys.Atom.Nuclei74.1267,Baran2020Phys.Lett.B805.135462,Baran2020Phys.Rev.C102.061301,Guo2022Phys.Rev.C105.024317,Guo2022Phys.Rev.Research4.023152,Guo2025Phys.Rev.C112.024310,Guo2026Phys.Rev.C114.034329}. Quartet order has also been studied in mass-imbalanced atomic mixtures and in models of charge-$4e$ superconductivity~\cite{PhysRevLett.131.193401,Shi2026arXiv2604.15056,Wang2026arXiv2612.00133}. In our previous work, we derived the quartet gap equation in the generalized Nambu--Gor'kov formalism and compared it with the quartet BCS theory for a one-dimensional four-component gas~\cite{Guo2026Phys.Rev.C114.034304}. At fixed density, we found a nonzero quartet order parameter throughout the crossover from weak to strong coupling.

In symmetric nuclear matter, it remains unclear whether the quartet condensate disappears continuously as the chemical potential increases at fixed temperature.
A continuous transition would occur on the Thouless line, which marks the limit of local stability of the normal state against quartet condensation~\cite{Roepke1998Phys.Rev.Lett.80.3177--3180,Sogo2009Phys.Rev.C79.051301}.
At a first-order transition, the order parameter jumps to zero when the grand potentials of the two phases become equal, while the normal state is still locally stable.
Such a separation of the phase boundary from the instability line occurs in pairing between fermions with mismatched Fermi surfaces~\cite{Strinati2018Phys.Rep.738.1--76}.
Here we ask whether a first-order transition is possible for quartets when all four components have the same dispersion and chemical potential.

To address this question, we expand the grand potential in powers of the quartet order parameter at fixed temperature and chemical potential~\cite{Chaikin1995}.
The quadratic coefficient $a$ vanishes on the Thouless line.
If the quartic coefficient $b$ is negative at $a=0$, even an infinitesimal order parameter lowers the grand potential, ruling out a continuous transition at that point.
A positive value of $b$ has been obtained for quartet condensation on a two-dimensional square lattice with an on-site two-body attraction~\cite{Tsuruta2014J.Phys.Soc.Jpn.83.094603}.
For a four-body attraction, we examine how the exchange of one fermion or a pair of fermions between two quartets affects the sign of $b$.

In this work, we calculate $b$ for a uniform quartet condensate within the static Hubbard--Stratonovich mean-field approximation~\cite{Hubbard1959Phys.Rev.Lett.3.77}.
We first consider the one-dimensional four-component Fermi gas with the four-body contact interaction~\cite{Nishida2010Phys.Rev.A82.043606} used in our previous work~\cite{Guo2026Phys.Rev.C114.034304}.
When the full Pauli blocking factor is retained, our previous gap equation yields the same Thouless criterion as the present approach.
The quartic coefficient inferred from that equation contains only one of the four one-fermion exchange terms.
We investigate whether the sign of $b$ changes when we include the remaining three terms and pair exchange.
In a three-dimensional four-component Fermi gas, we examine how the range of the four-body interaction affects the competition between one-fermion and pair exchange.
For symmetric nuclear matter, we then fit the strength and range of the interaction to the binding energy and point-matter radius of the $\alpha$ particle in vacuum.
With these parameters fixed, we determine how pair exchange shifts the zero of $b$ along the Thouless line.

This paper is organized as follows.
In Sec.~\ref{sec:formalism}, we introduce the Hamiltonian and derive the Landau expansions at fixed chemical potential and at fixed density.
In Sec.~\ref{sec:1d}, we compare the two exchange contributions in the one-dimensional four-component Fermi gas.
In Sec.~\ref{sec:3d}, we extend our analysis to three dimensions and apply it to symmetric nuclear matter.
In Sec.~\ref{sec:jump}, we discuss the density discontinuity at the first-order phase transition.
Finally, a summary and perspectives are given in Sec.~\ref{sec:summary}.
In Appendix~\ref{app:pair}, we derive the pair-exchange integral for a general quartet form factor.
In Appendix~\ref{app:ed}, we verify the quartic coefficient by exact diagonalization of few-level Hamiltonians.
We take $\hbar=c=k_{\rm B}=1$ throughout this paper.

\section{Theoretical framework}\label{sec:formalism}

\subsection{Hamiltonian and static mean field}

We consider four species of fermions labeled by $s=1,\dots,4$, all with the same mass $m$ and chemical potential $\mu$.
The Hamiltonian is given by
\begin{align}
\label{eq:H}
  H = \sum_{s=1}^{4}\sum_{\bm k}\varepsilon_{\bm k}\,c^\dagger_{s,\bm k}c_{s,\bm k}
      - \lambda\, Q^\dagger Q,
\end{align}
where $\varepsilon_{\bm k}=k^2/(2m)$ is the single-particle dispersion.
We take $\lambda>0$ so that $-\lambda Q^\dagger Q$ describes an attractive four-body interaction.
The quartet annihilation operator is defined as
\begin{align}
  Q = {}&\sum_{\bm k_1\cdots\bm k_4}\delta_{\bm k_1+\bm k_2+\bm k_3+\bm k_4,\bm 0}\,
      \phi(\bm k_1,\bm k_2,\bm k_3,\bm k_4)\nonumber\\
      &\times c_{4,\bm k_4}c_{3,\bm k_3}c_{2,\bm k_2}c_{1,\bm k_1},\label{eq:Q}
\end{align}
where $\phi$ is the quartet form factor.
The Kronecker delta restricts the interaction to quartets with zero center-of-mass momentum, $\bm k_1+\bm k_2+\bm k_3+\bm k_4=\bm 0$.
In this channel, the contact interaction of Ref.~\cite{Guo2026Phys.Rev.C114.034304} corresponds to $\lambda=-g$ and $\phi=1$ within the momentum cutoff.
In symmetric nuclear matter, the four species are spin-up and spin-down protons and neutrons.

With $\xi_{\bm k}=\varepsilon_{\bm k}-\mu$ and $\beta=1/T$, we write the Fermi distribution for momentum $\bm k_i$ ($i=1,\ldots,4$) as
\begin{align}
  f_i\equiv f(\xi_{\bm k_i})=\frac{1}{e^{\beta\xi_{\bm k_i}}+1},
  \qquad \bar f_i=1-f_i.\label{eq:fermi}
\end{align}

Introducing the quartet order parameter $\Delta=-\lambda\langle Q\rangle$, we obtain the grand-canonical mean-field Hamiltonian
\begin{align}
  K_{\rm MF}=K_0+\Delta Q^\dagger+\Delta^*Q+\frac{|\Delta|^2}{\lambda},\label{eq:KMF}
\end{align}
where $K_0=H_0-\mu N$, $H_0$ is the kinetic energy, and $N$ is the total particle number operator.
Restricting the quartet field to zero momentum excludes spatial fluctuations. The static Hubbard--Stratonovich approximation also neglects fluctuations in imaginary time.
For a given $\Delta$, the grand potential is
\begin{align}
  \Omega(\Delta) = \frac{|\Delta|^2}{\lambda}
    - T\ln{\rm Tr}\,e^{-\beta(K_0+\Delta Q^\dagger+\Delta^*Q)},\label{eq:Omega}
\end{align}
where the trace runs over the Fock space of all four species.
The stationarity condition $\partial\Omega/\partial\Delta^*=0$ recovers the self-consistency relation $\Delta=-\lambda\langle Q\rangle$.
We set the volume to unity and use $\sum_{\bm k}\to\int\rmd^d k/(2\pi)^d$ in the continuum, where $d$ is the spatial dimension.
At a stationary point the total density of the four species is $n=\sum_{s=1}^4 n_s=-\partial\Omega/\partial\mu$.

In one dimension, long-wavelength fluctuations preclude long-range order at finite temperature for a gas with a short-range interaction~\cite{Hohenberg1967Phys.Rev.158.383}. The one-dimensional transition discussed below refers to the static saddle point.

\subsection{Expansion of the grand potential}

Since $\Omega$ depends on $\Delta$ only through $D\equiv|\Delta|^2$, we expand at fixed $\mu$ and $T$,
\begin{align}
\label{eq:landau}
  \Omega(D)-\Omega_0 = a\,D + \frac{b}{2}D^2 + \frac{c}{3}D^3 + O(D^4),
\end{align}
where $\Omega_0$ is the grand potential of the free gas.
In the interaction picture with respect to $K_0$, we write $Q(\tau)=e^{\tau K_0}Qe^{-\tau K_0}$ and similarly for $Q^\dagger(\tau)$.
Writing $V=\Delta Q^\dagger+\Delta^*Q$, we use the imaginary-time evolution operator
\begin{align}
  e^{-\beta(K_0+V)}&=e^{-\beta K_0}T_\tau e^{-S_\Delta},\label{eq:evolution}\\*
  S_\Delta&=\int_0^\beta\!\rmd\tau\,
    \bigl[\Delta Q^\dagger(\tau)+\Delta^*Q(\tau)\bigr],\label{eq:source}
\end{align}
where $T_\tau$ denotes imaginary-time ordering and the thermal average in the free gas is defined by
\begin{align}
  \langle A\rangle_0
  =\frac{{\rm Tr}\bigl(e^{-\beta K_0}A\bigr)}
         {{\rm Tr}\,e^{-\beta K_0}} .\label{eq:average}
\end{align}
Equation~\eqref{eq:Omega} then gives
\begin{align}
  \Omega(D)-\Omega_0
    &=\frac{D}{\lambda}-T\ln\bigl\langle T_\tau e^{-S_\Delta}\bigr\rangle_0\nonumber\\*
    &=\frac{D}{\lambda}-\frac{T}{2}\bigl\langle T_\tau S_\Delta^2\bigr\rangle_0+O(D^2).\label{eq:secondcumulant}
\end{align}
In the cumulant expansion, particle-number conservation under $K_0$ requires equal numbers of $Q$ and $Q^\dagger$. Thus $\langle S_\Delta\rangle_0=0$, and the two cross terms at second order give equal integrals, canceling the factor $1/2!$,
\begin{align}
  &-\frac{T}{2}\bigl\langle T_\tau S_\Delta^2\bigr\rangle_0\nonumber\\*
  &\;=-TD\int_0^\beta\!\rmd\tau_1\int_0^\beta\!\rmd\tau_2\,
  \bigl\langle T_\tau Q(\tau_1)Q^\dagger(\tau_2)\bigr\rangle_0 .\label{eq:secondterm}
\end{align}
By time-translation invariance and the $\beta$ periodicity of the quartet correlator, one time integration gives a factor $\beta$ that cancels $T$.
Comparing with Eq.~\eqref{eq:landau}, we obtain
\begin{align}
  a &= \frac{1}{\lambda} - I_4,\label{eq:a}\\*
  I_4 &= \int_0^\beta\!\rmd\tau\,\bigl\langle T_\tau\,Q(\tau)\,Q^\dagger(0)\bigr\rangle_0 .\label{eq:I4corr}
\end{align}
Evaluating the four-fermion loop, one obtains
\begin{align}
  I_4 &= \sum_{\bm k_1\cdots\bm k_4}\delta_{\sum\bm k_i,\bm 0}\,|\phi|^2\,\frac{\Ffour}{\Xi},\label{eq:I4}\\*
  \Ffour &= \prod_{i=1}^4\bar f_i-\prod_{i=1}^4 f_i,
  \qquad
  \Xi = \sum_{i=1}^4\xi_{\bm k_i}.\label{eq:blocking}
\end{align}
In vacuum, there is no background gas, so that $f_i=0$ for all $i$ and $\Ffour=1$.
In a medium of finite density, the symmetric blocking factor $\Ffour$ accounts for the normal-state occupations of the four single-particle states.
The condition $a=0$, i.e., $1/\lambda=I_4(\mu,T)$, is the quartet Thouless criterion~\cite{Thouless1960Ann.Phys.10.553,Roepke1998Phys.Rev.Lett.80.3177--3180}.
At $T=0$ and $\mu=-B_4/4<0$, all $f_i$ vanish and the criterion reduces to the vacuum bound-state condition for a quartet with binding energy $B_4$.
For a given interaction, the solutions of $a(\mu,T)=0$ define the quartet Thouless line in the $(\mu,T)$ plane.

The sign of $b$ on the Thouless line determines the local behavior of the condensate~\cite{Chaikin1995}. For $b>0$, a minimum develops continuously from $D=0$ as $a$ becomes negative. For $b<0$, states with small finite $D$ already have lower grand potential than the normal state at $a=0$. The transition from a stable normal phase therefore occurs at $a>0$ and is first order. The line $a=0$ is then the normal spinodal. A sign change of $b$ on this line identifies a tricritical point if $c>0$ and no other minimum at finite $D$ preempts it.

Since each factor of $S_\Delta$ contributes one power of $\Delta$ or $\Delta^*$, we obtain the $D^2=|\Delta|^4$ term in Eq.~\eqref{eq:landau} from the fourth cumulant,
\begin{align}
  &\frac{b(\mu,T)}{2}D^2
  =-\frac{T}{4!}\bigl\langle T_\tau S_\Delta^4\bigr\rangle_{0,{\rm c}}\nonumber\\*
  &\quad=-\frac{T}{4!}\left[
    \bigl\langle T_\tau S_\Delta^4\bigr\rangle_0
    -3\bigl\langle T_\tau S_\Delta^2\bigr\rangle_0^2
  \right],\label{eq:fourthcumulant}
\end{align}
where the subscript $\mathrm{c}$ denotes the connected part.
The factor of three counts the ways of grouping the four factors of $S_\Delta$ into two pairs.
In $S_\Delta^4$, particle-number conservation selects the $\binom{4}{2}=6$ terms containing two $\Delta Q^\dagger$ and two $\Delta^*Q$.
Relabeling the imaginary times gives six identical integrals.
Dividing both sides by $D^2/2$, we obtain
\begin{align}
  b &=-\frac{T}{2}\int_0^\beta\!\rmd\tau_1\cdots\rmd\tau_4\nonumber\\*
    &\quad\times\bigl\langle T_\tau\,Q(\tau_1)Q(\tau_2)Q^\dagger(\tau_3)Q^\dagger(\tau_4)\bigr\rangle_{0,{\rm c}} .\label{eq:bdef}
\end{align}

\begin{figure}[tb]\centering
\includegraphics[width=\columnwidth]{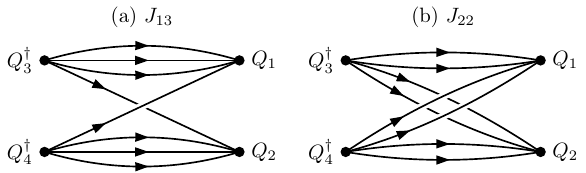}
\caption{\label{fig:wick}Representative connected contractions in Eq.~\eqref{eq:bdef}.
Arrows point from creation to annihilation vertices, with $Q_i=Q(\tau_i)$.
The two quartets exchange (a)~one fermion (species~1) or (b)~a pair (species~1 and~2).
AI tools assisted with the TikZ code for these diagrams.}
\end{figure}

For each species, the two fermion lines in Eq.~\eqref{eq:bdef} can form a direct contraction ($\tau_3\to\tau_1$, $\tau_4\to\tau_2$) or a crossed contraction ($\tau_3\to\tau_2$, $\tau_4\to\tau_1$).
Of the $2^4=16$ Wick contractions, only the two in which all four species contract in the same way are disconnected.
The remaining 14 describe the exchange of one fermion or a pair between two quartets [Fig.~\ref{fig:wick}(a) and (b), respectively].
We label these two cases $1$--$3$ and $2$--$2$ according to how the four lines from one $Q^\dagger$ vertex split between the two $Q$ vertices.

Interchanging the two $Q^\dagger$ vertices converts a contraction with one crossed species into one with three crossed species and leaves the integral unchanged.
There are thus $4+4=8$ contractions for one-fermion exchange and $\binom{4}{2}=6$ for pair exchange.
Each crossed species introduces a minus sign.
Together with the minus sign in Eq.~\eqref{eq:bdef}, this gives a plus sign for one-fermion exchange and a minus sign for pair exchange.
Combining each contraction with its partner cancels the factor $1/2$.
Denoting the two types of exchange integrals by $J_{13}$ and $J_{22}$, we obtain
\begin{align}
\label{eq:bgen}
  b = \sum_{s=1}^{4}J_{13}^{(s)} - \sum_{p=1}^{3}J_{22}^{(p)},
\end{align}
where $s$ labels the exchanged species and $p$ labels the three partitions $(12)(34)$, $(13)(24)$, and $(14)(23)$.

For the exchange of a fermion of species~1, the three remaining fermions propagate together between two vertices [Fig.~\ref{fig:wick}(a)].
We denote their propagator, including the two form factors, by $S_{\bm k}(z)$, where $\bm k$ is the momentum of the exchanged fermion.
The contraction contains two such propagators and two free propagators of species~1, giving
\begin{align}
  J_{13}^{(1)} &= T\sum_n\sum_{\bm k}\frac{S_{\bm k}(i\omega_n)^2}{(i\omega_n-\xi_{\bm k})^2},\label{eq:J13}\\*
  S_{\bm k_1}(z) &= \sum_{\bm k_2\bm k_3\bm k_4}\!\delta_{\sum\bm k_i,\bm 0}
     \frac{|\phi|^2\,\Nfac_{234}}{z+\xi_{\bm k_2}+\xi_{\bm k_3}+\xi_{\bm k_4}},\label{eq:S}
\end{align}
where $\omega_n=(2n+1)\pi T$ is a fermionic Matsubara frequency and $\Nfac_{234}=f_2f_3f_4+\bar f_2\bar f_3\bar f_4$ accounts for the propagation of three holes or three particles.
The other $J_{13}^{(s)}$ follow by permuting the species labels.

For pair exchange [Fig.~\ref{fig:wick}(b)], we consider the partition $(12)(34)$ and write $\bm k_{1,2}=\bm P/2\pm\bm q$ and $\bm k_{3,4}=-\bm P/2\pm\bm r$.
To simplify $J_{22}$, we first consider a separable form factor $\phi=w(\bm P)\,\chi(\bm q)\,\chi(\bm r)$, which allows us to sum over $\bm q$ and $\bm r$ independently.
This factorization is exact for the Gaussian interaction in three dimensions (Sec.~\ref{sec:3d}).
The one-dimensional cutoff (Sec.~\ref{sec:1d}) couples $\bm q$ and $\bm r$ and requires the general expression derived in Appendix~\ref{app:pair}.
We define the pair propagator
\begingroup
\medmuskip=2.5mu \thickmuskip=3mu
\begin{align}
\label{eq:B}
  B(\bm P,i\Omega_m) = \sum_{\bm q}\!|\chi(\bm q)|^2
     \frac{1-f(\xi_+)-f(\xi_-)}{\xi_++\xi_--i\Omega_m},
\end{align}
\endgroup
where $\xi_\pm=\xi_{\bm P/2\pm\bm q}$ and $\Omega_m=2m\pi T$ is a bosonic Matsubara frequency.
Since the quartet field is static and uniform, the two pairs carry opposite frequencies and momenta.
For an inversion-symmetric dispersion and an even $\chi$, we have $B(-\bm P,-i\Omega_m)=B(\bm P,i\Omega_m)^*$.
The two pair propagators thus give a factor $|B|^2$ in $I_4$.
This product occurs twice in the pair-exchange diagram, so that
\begin{align}
  I_4 &= T\sum_m\sum_{\bm P}|w(\bm P)|^2\,|B(\bm P,i\Omega_m)|^2,\label{eq:sep}\\*
  J_{22}^{(12)(34)} &= T\sum_m\sum_{\bm P}|w(\bm P)|^4\,|B(\bm P,i\Omega_m)|^4 .\label{eq:J22}
\end{align}
It follows that $J_{22}^{(12)(34)}\geq0$ for this form factor.

If $\phi$ is invariant under permutations of the four species, the four $J_{13}^{(s)}$ are equal, as are the three $J_{22}^{(p)}$.
Denoting their common values by $J_{13}$ and $J_{22}$, respectively, we find
\begin{align}
\label{eq:bsym}
  b = 4J_{13}-3J_{22}.
\end{align}
In Appendix~\ref{app:ed}, we compare the quartic coefficient in Eq.~\eqref{eq:bgen} with that extracted independently by exact diagonalization of few-level Hamiltonians.

\subsection{Relation to the one-species gap equation}\label{sec:oneSpecies}

We next examine which terms in Eq.~\eqref{eq:bgen} are included in our previous gap equation~\cite{Guo2026Phys.Rev.C114.034304}.
In that equation, the quartet condensate contributes a self-energy $\Sigma_{\bm k}(i\omega_n)=D\,S_{\bm k}(i\omega_n)$ to the propagator of species~1, while the other three propagators in $S_{\bm k}$ are free.
The three-hole contribution to the nucleon self-energy in quartet-condensed nuclear matter has the same structure~\cite{Sogo2010Phys.Rev.C81.064310,schuck2012quartetting}.

In the present notation, the gap equation for a nonzero quartet field reads $1/\lambda=-G(D)$, where
\begin{align}
\label{eq:gap}
  G(D) = T\sum_n\sum_{\bm k}\frac{S_{\bm k}(i\omega_n)}{i\omega_n-\xi_{\bm k}-D\,S_{\bm k}(i\omega_n)} .
\end{align}
Integrating $1/\lambda+G(D')$ over $D'$ from $0$ to $D$ at fixed $\mu$ and $T$, we obtain the grand potential associated with the gap equation of Ref.~\cite{Guo2026Phys.Rev.C114.034304},
\begin{align}
  \Omega_1(D)-\Omega_0 = {}&\frac{D}{\lambda}\nonumber\\
   &- T\sum_{n,\bm k}\ln\Bigl[1-\frac{D\,S_{\bm k}(i\omega_n)}{i\omega_n-\xi_{\bm k}}\Bigr] .\label{eq:Omega1}
\end{align}
To compare the quadratic coefficients, we set $D=0$ in Eq.~\eqref{eq:gap} and substitute $S_{\bm k}$ from Eq.~\eqref{eq:S}.
With $X=\sum_{i=2}^4\xi_{\bm k_i}$, the Matsubara sum gives
\begin{align}
  T\sum_n\frac{1}{(i\omega_n-\xi_{\bm k_1})(i\omega_n+X)}\nonumber\\*
  \qquad{}=\frac{f_1+f(X)-1}{\Xi}.\label{eq:matsubara}
\end{align}
Using $\Nfac_{234}f(X)=f_2f_3f_4$, we find that the numerator in Eq.~\eqref{eq:matsubara} multiplied by $\Nfac_{234}$ is $\prod_i f_i-\prod_i\bar f_i=-\Ffour$.
Thus $G(0)=-I_4$, and the two approaches give the same Thouless criterion when we retain the full blocking factor $\Nfac_{234}$.
In the numerical calculations of Ref.~\cite{Guo2026Phys.Rev.C114.034304}, we used the approximation $\Nfac_{234}\simeq1$.

Differentiating Eq.~\eqref{eq:gap} with respect to $D$ at fixed $\mu$ and $T$ gives $G'(0)=J_{13}^{(1)}(\mu,T)$.
The expansion of Eq.~\eqref{eq:Omega1} therefore reads
\begin{align}
  \Omega_1(D)-\Omega_0=aD+\frac{1}{2}J_{13}^{(1)}D^2+O(D^3).\label{eq:Omega1exp}
\end{align}
The one-species gap equation retains only the exchange of a fermion of species~1.
For a permutation-symmetric vertex, including the other three species gives $4J_{13}$.
Pair exchange contributes $-3J_{22}$ and can make $b$ negative even when $J_{13}>0$.

\subsection{Expansion at fixed density}\label{sec:fixedDensity}

We now examine how fixing the total density $n$ affects the quartic coefficient.
For a given $D$, the number equation reads
\begin{align}
  n&=-\left(\frac{\partial\Omega}{\partial\mu}\right)_{T,D}\nonumber\\*
   &=n_0(\mu,T)-(\partial_\mu a)(\mu,T)D+O(D^2),\label{eq:number}
\end{align}
where $n_0(\mu,T)=-(\partial_\mu\Omega_0)(\mu,T)$ is the total density in the normal state ($D=0$).
When we turn on the quartet field at fixed temperature, we shift the chemical potential from its normal-state value $\mu_0(n,T)$ to $\mu=\mu_0+\delta\mu$ to keep the total density fixed.
Expanding the normal-state density about $\mu_0$, we obtain
\begin{align}
  &n_0(\mu_0+\delta\mu,T)\nonumber\\*
  &\quad=n_0(\mu_0,T)+\kappa(\mu_0,T)\,\delta\mu+O((\delta\mu)^2),\label{eq:normalexp}
\end{align}
where $\kappa(\mu,T)\equiv[\partial n_0(\mu,T)/\partial\mu]_T$ is the normal-state density response.
We take the derivative at fixed $T$ and evaluate it at $\mu=\mu_0(n,T)$ in Eq.~\eqref{eq:normalexp}.
Since $n_0(\mu_0,T)=n$, the shift in $\mu$ must offset the density change due to the condensate.
Substituting Eq.~\eqref{eq:normalexp} into Eq.~\eqref{eq:number}, we obtain
\begin{gather}
  \kappa(\mu_0,T)\,\delta\mu=(\partial_\mu a)(\mu_0,T)D+O(D^2),\label{eq:densitybalance}\\*
  \delta\mu=\frac{(\partial_\mu a)(\mu_0,T)}{\kappa(\mu_0,T)}D+O(D^2).\label{eq:mushift}
\end{gather}

At fixed density, we denote the quartic coefficient of the uniform Helmholtz free energy $F$ by $b_n(n,T)$.
We write $F(n,T,D)$ and its normal-state value $F_0(n,T)$ as
\begin{align}
  F(n,T,D)&=\Omega(\mu,T,D)+\mu n,\label{eq:F}\\*
  F_0(n,T)&\equiv F(n,T,0)=\Omega_0(\mu_0,T)+\mu_0 n.\label{eq:F0}
\end{align}

Since $\delta\mu=O(D)$, we retain terms through $(\delta\mu)^2$ in the Taylor expansion of $\Omega_0$ about $\mu_0$ and through $\delta\mu$ in that of $a$.
From Eq.~\eqref{eq:landau}, we obtain
\begin{align}
  &F(n,T,D)-F_0(n,T)\nonumber\\*
  &\quad=\Omega(\mu,T,D)-\Omega_0(\mu_0,T)+n\,\delta\mu\nonumber\\*
  &\quad=\Omega_0(\mu,T)-\Omega_0(\mu_0,T)+n\,\delta\mu\nonumber\\*
  &\qquad+a(\mu,T)D+\frac{b(\mu,T)}{2}D^2+O(D^3)\nonumber\\*
  &\quad=-n\,\delta\mu-\frac{\kappa(\mu_0,T)}{2}(\delta\mu)^2+n\,\delta\mu\nonumber\\*
  &\qquad+\bigl[a(\mu_0,T)+(\partial_\mu a)(\mu_0,T)\,\delta\mu\bigr]D\nonumber\\*
  &\qquad+\frac{b(\mu_0,T)}{2}D^2+O(D^3)\nonumber\\*
  &\quad=a(\mu_0,T)D+\frac{b(\mu_0,T)}{2}D^2\nonumber\\*
  &\qquad+(\partial_\mu a)(\mu_0,T)D\,\delta\mu\nonumber\\*
  &\qquad-\frac{\kappa(\mu_0,T)}{2}(\delta\mu)^2+O(D^3).\label{eq:Fexp}
\end{align}
Here we have used $(\partial_\mu\Omega_0)(\mu_0,T)=-n_0(\mu_0,T)=-n$ and $(\partial_\mu^2\Omega_0)(\mu_0,T)=-\kappa(\mu_0,T)$.
Substituting Eq.~\eqref{eq:mushift} into Eq.~\eqref{eq:Fexp} and identifying the quartic term $b_n(n,T)D^2/2$, we find
\begin{align}
\label{eq:bn}
  b_n(n,T)=b(\mu_0,T)
  +\frac{\bigl[(\partial_\mu a)(\mu_0,T)\bigr]^2}{\kappa(\mu_0,T)}.
\end{align}
If we hold $\mu$ fixed at $\mu_0$ as we vary $D$, the quartic coefficient in $\Omega$ is $b(\mu_0,T)$.
The second term in Eq.~\eqref{eq:bn} arises from adjusting $\mu$ to keep $n$ fixed.

For the free gas, we obtain
\begin{align}
  \kappa(\mu,T)
  &=\frac{\partial n_0(\mu,T)}{\partial\mu}
   =\frac{\partial}{\partial\mu}\left[4\sum_{\bm k}f(\xi_{\bm k})\right]\nonumber\\*
  &=4\beta\sum_{\bm k}f(\xi_{\bm k})[1-f(\xi_{\bm k})]>0,\label{eq:kappa}
\end{align}
since $0<f(\xi_{\bm k})<1$ at finite temperature.
Thus $b_n(n,T)\ge b(\mu_0,T)$, with equality only for $(\partial_\mu a)(\mu_0,T)=0$.

We next consider the case $b(\mu_0,T)<0<b_n(n,T)$.
For small negative $a(\mu_0,T)$, we minimize $F(n,T,D)$ with respect to $D$ at fixed $n$ and $T$.
The normal-state number equation $n_0(\mu_0,T)=n$ then fixes $\mu_0(n,T)$ throughout the minimization.
The stationarity condition
\begin{align}
  0&=\left(\frac{\partial F}{\partial D}\right)_{n,T}\nonumber\\*
   &=a(\mu_0,T)+b_n(n,T)D+O(D^2)\label{eq:stationary}
\end{align}
gives a local minimum at
\begin{align}
  D_{\min}(n,T)=-\frac{a(\mu_0,T)}{b_n(n,T)}+O(a^2).\label{eq:Dmin}
\end{align}
Substituting $D_{\min}$ into the free energy, we obtain
\begin{align}
  &F(n,T,D_{\min})-F_0(n,T)\nonumber\\*
  &\quad=a(\mu_0,T)D_{\min}+\frac{b_n(n,T)}{2}D_{\min}^2+O(a^3)\nonumber\\*
  &\quad=-\frac{a(\mu_0,T)^2}{b_n(n,T)}
          +\frac{a(\mu_0,T)^2}{2b_n(n,T)}+O(a^3)\nonumber\\*
  &\quad=-\frac{a(\mu_0,T)^2}{2b_n(n,T)}+O(a^3).\label{eq:Fmin}
\end{align}

To test the stability of the uniform condensate at $D=D_{\min}>0$, we treat the two halves of the system as independent bulk regions and neglect the interface energy.
We transfer particles from one half to the other.
The densities become $n+\delta n$ and $n-\delta n$, leaving the total particle number unchanged.
At fixed $T$ and interaction strength, we allow $D$ to relax to its local minimum in each half.
Writing $F(n)\equiv F(n,T,D_{\min})$ for brevity, we find that the bulk Helmholtz free energy density of the system changes by
\begin{align}
  \delta F
  &=\frac{F(n+\delta n)+F(n-\delta n)}{2}-F(n)\nonumber\\*
  &=\frac{1}{2}\frac{\rmd^2 F(n)}{\rmd n^2}(\delta n)^2
    +O\bigl((\delta n)^4\bigr).\label{eq:densityfluctuation}
\end{align}
The terms linear in $\delta n$ cancel between the two halves.
If $\rmd^2 F(n)/\rmd n^2<0$, a small density fluctuation lowers the free energy.

To evaluate this curvature, we first calculate $\partial a/\partial n$.
We differentiate the normal-state number equation $n_0(\mu_0,T)=n$ with respect to $n$ at fixed $T$ and obtain $\kappa(\mu_0,T)(\partial\mu_0/\partial n)_T=1$.
Since $a$ depends on $n$ through $\mu_0(n,T)$, we obtain
\begin{align}
  \frac{\partial}{\partial n}a(\mu_0,T)
  &=(\partial_\mu a)(\mu_0,T)\left(\frac{\partial\mu_0}{\partial n}\right)_T\nonumber\\*
  &=\frac{(\partial_\mu a)(\mu_0,T)}{\kappa(\mu_0,T)}.\label{eq:an}
\end{align}
We use Eq.~\eqref{eq:Fmin} to evaluate the second derivative in Eq.~\eqref{eq:densityfluctuation} and then take the limit $a(\mu_0,T)\to0^-$.
Terms proportional to $a$ or $a^2$ vanish in this limit.
The second derivative of $-a^2/(2b_n)$ therefore reduces to $-(\partial a/\partial n)^2/b_n$.
Using Eq.~\eqref{eq:an} and $\partial_n F_0(n,T)=\mu_0(n,T)$, we obtain
\begin{align}
  &\lim_{a(\mu_0,T)\to0^-}\frac{\rmd^2 F(n)}{\rmd n^2}\nonumber\\*
  &\quad=\frac{\partial^2 F_0(n,T)}{\partial n^2}
          -\frac{1}{b_n(n,T)}
           \left[\frac{\partial}{\partial n}a(\mu_0,T)\right]^2\nonumber\\*
  &\quad=\frac{1}{\kappa(\mu_0,T)}
          -\frac{\bigl[(\partial_\mu a)(\mu_0,T)\bigr]^2}
                {b_n(n,T)\,\kappa(\mu_0,T)^2}\nonumber\\*
  &\quad=\frac{b(\mu_0,T)}{b_n(n,T)\,\kappa(\mu_0,T)}<0,\label{eq:curvature}
\end{align}
where we have used Eq.~\eqref{eq:bn} in the last step and evaluated the result at $a(\mu_0,T)=0$.
For small negative $a$, $F(n,T,D)$ has a local minimum at $D=D_{\min}>0$ when we vary $D$ at fixed $n$ and $T$.
However, the negative curvature in Eq.~\eqref{eq:curvature} implies $\delta F<0$ in Eq.~\eqref{eq:densityfluctuation} for sufficiently small nonzero $\delta n$, so the uniform condensate is unstable against density fluctuations.

\section{One-dimensional four-component Fermi gas}\label{sec:1d}

\begin{figure*}[tb]\centering
\includegraphics[width=\textwidth]{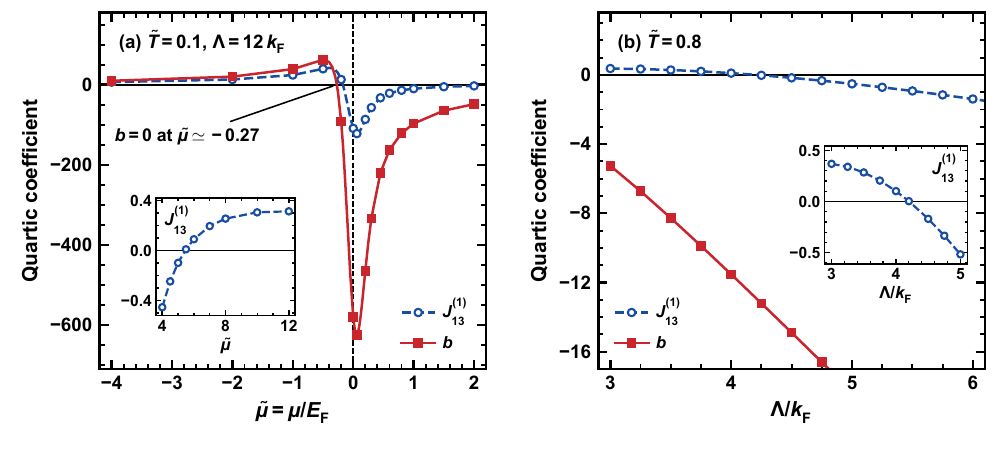}
\caption{\label{fig:1d}Quartic coefficients $J_{13}^{(1)}$ (circles) and $b$ (squares) for the one-dimensional four-component Fermi gas in the units of Table~\ref{tab:1d}.
(a)~Dependence on the chemical potential at $\tilde T=0.1$ and $\Lambda=12k_{\rm F}$, where $k_{\rm F}$ is the Fermi momentum. The vertical dashed line marks $\mu=0$. The inset shows $J_{13}^{(1)}$ at larger $\tilde\mu$.
(b)~Cutoff dependence at $\tilde T=0.8$ and fixed normal-state density ($\tilde\mu=1.222$). The inset shows $J_{13}^{(1)}$ near its zero. The curve for $b$ continues below the plotted range.
AI tools assisted with the Matplotlib code for the plots and insets.}
\end{figure*}

We first apply the formalism to the one-dimensional four-component Fermi gas studied in Ref.~\cite{Guo2026Phys.Rev.C114.034304}.
For Table~\ref{tab:1d} and Fig.~\ref{fig:1d}(b), we fix the total normal-state line density $n$ of the four species.
We use the Fermi momentum $k_{\rm F}=\pi n/4$ and the Fermi energy $E_{\rm F}=k_{\rm F}^2/(2m)$ as the units of momentum and energy, respectively.
We define $\tilde T=T/E_{\rm F}$ and $\tilde\mu=\mu/E_{\rm F}$.
In these units, $n/k_{\rm F}=4/\pi$, and the number equation $n=4\sum_k f(\varepsilon_k-\mu_0)$ determines $\mu_0/E_{\rm F}$ as a function of $\tilde T$ alone.
In Fig.~\ref{fig:1d}(a), we instead vary $\mu$ and hence the density, keeping $k_{\rm F}$ and $E_{\rm F}$ fixed as reference scales.

We regularize the four-body contact interaction by imposing the cutoff $k_1^2+k_2^2+k_3^2\le\Lambda^2$ on the three independent momenta.
The momentum of the fourth fermion is fixed by $k_4=-(k_1+k_2+k_3)$.
The cutoff is therefore symmetric under permutations of species~1, 2, and~3 but singles out species~4.
Each pair partition groups species~4 with one of the other three species, so all three partitions remain equivalent.
Equation~\eqref{eq:bgen} reduces to
\begin{align}
\label{eq:b1d}
  b = 3J_{13}^{(1)}+J_{13}^{(4)}-3J_{22},
\end{align}
where $J_{13}^{(1)}$ is the quartic coefficient obtained from the one-species gap equation.
Since the cutoff couples the relative momenta of the two pairs, we calculate $J_{22}$ from Eq.~\eqref{eq:pairtrace}.
Each exchange term contains five independent momentum integrals.
We absorb their common factor $(2\pi)^{-5d}$ into the units of the quartic coefficients in both dimensions.
In one dimension, the resulting unit is $k_{\rm F}^5/[(2\pi)^5 E_{\rm F}^3]$.

For each temperature and cutoff in Table~\ref{tab:1d}, we first evaluate $I_4(\mu_0,T)$ from Eq.~\eqref{eq:I4}.
We then choose $\lambda$ to satisfy the Thouless criterion $1/\lambda=I_4(\mu_0,T)$.
Since $\lambda$ enters only the quadratic coefficient $a$, we can evaluate $b(\mu_0,T)$ directly from Eq.~\eqref{eq:b1d}.
Here the prescribed density selects the normal state about which we expand $\Omega$ at fixed $\mu=\mu_0$.
Keeping $n$ fixed as the quartet field develops would instead give $b_n(n,T)$ in Eq.~\eqref{eq:bn}.

As a numerical check, we evaluate the same normal-state loop $I_4$ in three ways.
We group the fermions as \mbox{$1+(234)$}, \mbox{$4+(123)$}, and \mbox{$(12)+(34)$}, using the integration variables of $J_{13}^{(1)}$, $J_{13}^{(4)}$, and $J_{22}$, respectively.
In each case we impose the same cutoff on $k_1^2+k_2^2+k_3^2$.
For all points in Table~\ref{tab:1d}, the last two results agree with the first to within a relative difference of $8\times10^{-4}$.

\begin{table*}[tb]\centering
\caption{\label{tab:1d}Quartic coefficients for the one-dimensional gas on the Thouless line at fixed normal-state density.
We compare $J_{13}^{(1)}(\mu_0,T)$ with $b(\mu_0,T)$ in Eq.~\eqref{eq:b1d}.
Both coefficients are in units of $k_{\rm F}^5/[(2\pi)^5 E_{\rm F}^3]$.
Here $\tilde T=T/E_{\rm F}$ and $\tilde\mu=\mu_0(n,T)/E_{\rm F}$.}
\begin{ruledtabular}
\begin{tabular}{rrrrrrrr}
 & & \multicolumn{2}{c}{$\Lambda/k_{\rm F}=6$} & \multicolumn{2}{c}{$\Lambda/k_{\rm F}=12$} & \multicolumn{2}{c}{$\Lambda/k_{\rm F}=24$}\\
\cline{3-4}\cline{5-6}\cline{7-8}
$\tilde T$ & $\tilde\mu$ & $J_{13}^{(1)}$ & $b$ & $J_{13}^{(1)}$ & $b$ & $J_{13}^{(1)}$ & $b$\\
\hline
$0.05$ & $1.002$ & $-0.92$ & $-48.2$ & $-9.68$ & $-96.6$ & $-28.3$ & $-180.6$\\
$0.40$ & $1.124$ & $-1.68$ & $-38.7$ & $-11.16$ & $-89.3$ & $-30.9$ & $-177.6$\\
$0.80$ & $1.222$ & $-1.39$ & $-25.3$ & $-8.85$ & $-66.8$ & $-24.8$ & $-139.6$\\
$1.30$ & $1.191$ & $-0.75$ & $-14.8$ & $-5.77$ & $-45.2$ & $-17.2$ & $-100.0$\\
$2.00$ & $0.954$ & $-0.26$ & $-7.6$ & $-3.22$ & $-28.0$ & $-10.8$ & $-66.8$\\
$3.00$ & $0.361$ & $-0.01$ & $-3.4$ & $-1.50$ & $-15.9$ & $-6.1$ & $-42.0$\\
\end{tabular}
\end{ruledtabular}
\end{table*}

Table~\ref{tab:1d} shows that $J_{13}^{(1)}$ and $b$ are both negative at all the temperatures and cutoffs listed.
To determine where their signs differ, we vary $\tilde\mu$ at $\tilde T=0.1$ and $\Lambda=12k_{\rm F}$ [Fig.~\ref{fig:1d}(a)].
Both coefficients are positive in the dilute limit.
As $\tilde\mu$ increases, $b$ becomes negative at $\tilde\mu\simeq-0.27$, followed by $J_{13}^{(1)}$ at $\tilde\mu\simeq-0.17$.
Both coefficients reach minima near $\tilde\mu=0.06$ and then increase.
$J_{13}^{(1)}$ becomes positive again at $\tilde\mu\simeq5.45$ [inset of Fig.~\ref{fig:1d}(a)], whereas $b$ remains negative at all sampled points from its minimum to $\tilde\mu=12$.
At $\tilde\mu=6$, for example, the one-fermion exchange terms sum to $0.76$, while pair exchange contributes $-16.68$.

At the same cutoff, we find that $b$ vanishes at nearly the same value of $\mu/T$ for three different temperatures.
We obtain $\mu/T\simeq-2.75$, $-2.72$, and $-2.67$ for $\tilde T=0.05$, $0.1$, and $0.2$, respectively.
The normal-state occupation is largest at $k=0$, where $\xi_0=-\mu$.
At the zero of $b$, even this state has an occupation of only $f(-\mu)=1/(e^{-\mu/T}+1)\simeq 0.06$ at all three temperatures.

Changing the cutoff can reverse the sign of $b$ even at fixed $\mu$ and $T$, where all normal-state occupations remain unchanged.
At $\tilde T=0.1$, reducing $\Lambda/k_{\rm F}$ from 12 to 6 shifts the zero of $b$ from $\mu/T\simeq-2.72$ to $-2.61$.
For example, at $\mu/T=-2.65$ we find $b<0$ for $\Lambda=12k_{\rm F}$ and $b>0$ for $\Lambda=6k_{\rm F}$.

To compare the cutoff dependence of $b$ and $J_{13}^{(1)}$, we return to the normal-state density of Table~\ref{tab:1d} and vary $\Lambda$ at $\tilde T=0.8$ [Fig.~\ref{fig:1d}(b)].
With increasing $\Lambda$, $J_{13}^{(1)}$ changes from positive to negative near $\Lambda=4.2k_{\rm F}$.
The full coefficient $b$ is negative throughout the range studied, decreasing from $-5.25$ at $\Lambda=3k_{\rm F}$ to $-249.7$ at $\Lambda=48k_{\rm F}$.
At $\Lambda=3k_{\rm F}$, for example, the sum of the four one-fermion exchange terms is $1.59$, while pair exchange contributes $-6.84$.
Thus pair exchange can reverse the sign of the quartic coefficient.

To understand the cutoff dependence in Fig.~\ref{fig:1d}(b), we first consider $I_4$ at finite density.
When all four momenta are large, $\Ffour\simeq 1$ and $I_4$ contains the same term linear in $\Lambda$ as in vacuum.
This term cancels in $a=1/\lambda-I_4$ when we express $\lambda$ in terms of the vacuum four-body scattering length~\cite{Guo2026Phys.Rev.C114.034304}.
When one momentum $k_i$ is small and the other three are large, however, $\Ffour\simeq 1-f_i$.
The $-f_i$ term gives a contribution to $I_4$ proportional to $\ln(\Lambda/k_{\rm F})$ that is absent in vacuum.

To see how this logarithm enters $J_{13}^{(1)}$, we consider the same momentum region in Eq.~\eqref{eq:S}.
At fixed $k$ and $i\omega_n$, the denominator for the three remaining fermions reduces at large momenta to $p^2+q^2+(p+q)^2$ in our units, where $p$ and $q$ are the two independent momenta.
Integration over $p$ and $q$ with measure $\rmd p\,\rmd q/(2\pi)^2$ gives the same leading term $S_0=\ell/(2\pi\sqrt{3})$ for all four species, with $\ell=\ln(\Lambda/k_{\rm F})$.
Keeping only $S_0$ in Eq.~\eqref{eq:J13} and using Eq.~\eqref{eq:kappa}, we obtain the leading contribution
\begin{align}
  \left.J_{13}^{(s)}(\mu_0,T)\right|_{S_k=S_0}
  &= S_0^2\sum_k\frac{\partial f(\xi_k)}{\partial\xi_k}\bigg|_{\mu=\mu_0}\nonumber\\*
  &=-\frac{\kappa(\mu_0,T)}{4}S_0^2.\label{eq:selfunblock}
\end{align}
At $\tilde T=0.8$, Eq.~\eqref{eq:selfunblock} gives $-11.45$ for the coefficient of $\ell^2$ in the units of Table~\ref{tab:1d}.
Fitting the full $J_{13}^{(1)}$ to $A\ell^2+B\ell+C+E k_{\rm F}/\Lambda$ over $6\leq\Lambda/k_{\rm F}\leq48$, we obtain $A=-12.24$, within $7\%$ of this estimate.

For $\Lambda/k_{\rm F}=12$, 24, and 48, the ratio $J_{13}^{(4)}/J_{13}^{(1)}$ increases from $0.58$ to $0.72$ and $0.80$, respectively.
Over the same range, $J_{22}$ grows more slowly than $|J_{13}^{(1)}|$, and $b/J_{13}^{(1)}$ decreases from $7.5$ to $5.6$ and $4.9$.
The ratio thus approaches four as the one-fermion exchange terms become equal and dominate Eq.~\eqref{eq:b1d}.

At fixed density, the chemical potential shifts by $\delta\mu=D S_0$ to compensate for the common shift of the four single-particle spectra at leading logarithmic order.
Equation~\eqref{eq:mushift} then gives $(\partial_\mu a)(\mu_0,T)=\kappa(\mu_0,T)S_0+O(1)$.
The correction in Eq.~\eqref{eq:bn} is therefore
\begin{align}
  \frac{[(\partial_\mu a)(\mu_0,T)]^2}{\kappa(\mu_0,T)}
  =\kappa(\mu_0,T)S_0^2+O(\ell).\label{eq:shift}
\end{align}
This cancels the sum of the four $\ell^2$ terms in Eq.~\eqref{eq:selfunblock}, although $b_n(n,T)$ can still depend on the cutoff through subleading terms.

\section{Four-component Fermi gas in three dimensions and symmetric nuclear matter}\label{sec:3d}

\subsection{Separable force}

In the one-dimensional gas, we found that pair exchange can make $b$ negative even when the sum of the four one-fermion exchange terms is positive.
We now ask whether the same effect occurs in symmetric nuclear matter.
To address this question, we first vary the range of the four-body interaction in a three-dimensional four-component Fermi gas and compare the two exchange contributions.
We then fix the strength and range of the interaction using the properties of the $\alpha$ particle in vacuum.

We describe the finite-range four-body interaction by the Gaussian form factor
\begin{align}
\label{eq:phi3d}
  \phi(\bm k_1,\dots,\bm k_4) = \exp\Bigl(-\frac{1}{2k_{\rm G}^2}\sum_{i=1}^4 k_i^2\Bigr).
\end{align}
Here $k_{\rm G}$ is the width of the Gaussian in momentum space, and $1/k_{\rm G}$ sets the range of the interaction.
For the partition $(12)(34)$, we have $\sum_i k_i^2=P^2+2q^2+2r^2$.
Equation~\eqref{eq:phi3d} then takes the separable form $\phi=w(\bm P)\chi(\bm q)\chi(\bm r)$, with $w(\bm P)=e^{-P^2/(2k_{\rm G}^2)}$ and $\chi(\bm q)=e^{-q^2/k_{\rm G}^2}$.
We can therefore calculate $I_4$ and $J_{22}$ from Eqs.~\eqref{eq:sep} and \eqref{eq:J22}, respectively.
Since Eq.~\eqref{eq:phi3d} is invariant under all permutations, we use Eq.~\eqref{eq:bsym} to calculate $b$.

We perform the angular integrations in Eqs.~\eqref{eq:I4} and \eqref{eq:S} analytically and evaluate $S_{\bm k}(z)$ from the spectral density of the three-fermion states at each $|\bm k|$.
For both fermionic and bosonic Matsubara frequencies, we sum explicitly over nonnegative indices up to $\lfloor 60 E_{\rm u}/(2\pi T)\rfloor$, where $E_{\rm u}$ is the energy unit specified in Table~\ref{tab:3d}.
For the radius dependence studied in Sec.~\ref{sec:nuclear}, we extend the bosonic sum to $\lfloor 100 E_{\rm u}/(2\pi T)\rfloor$ on the finest grid.
We account for negative frequencies by complex conjugation and approximate the high-frequency tails by integrals on a logarithmic grid.
As a check, we compare $-G(0)$ from Eq.~\eqref{eq:gap} and the pair representation of $I_4$ in Eq.~\eqref{eq:sep} with the direct evaluation of $I_4$ in Eq.~\eqref{eq:I4}.
The relative deviations are of order $10^{-4}$ or less.
In tests at $T=0.05 E_{\rm u}$ with $k_{\rm u}/k_{\rm G}=1$ and $0.25$, the two finest grids give values of $J_{13}$ that agree to within $2\times10^{-4}$ in relative terms.

We used GPT-6.2 (OpenAI) and Claude Opus 5.5 (Anthropic) to help check the derivations, develop the numerical code, and carry out the calculations in one and three dimensions.
We checked the exchange factors by exact diagonalization (Appendix~\ref{app:ed}) and tested the numerical results by comparing independent evaluations of $I_4$ and refining the integration grids.

\subsection{Dependence on the interaction range}

For the three-dimensional gas, we take $k_{\rm F}$ and $\varepsilon_{\rm F}=k_{\rm F}^2/(2m)$ as units and define $\tilde T=T/\varepsilon_{\rm F}$ and $\tilde\mu=\mu/\varepsilon_{\rm F}$.
For Fig.~\ref{fig:3d}(a) and the first four rows of Table~\ref{tab:3d}, we fix the normal-state density $n$.
At each temperature, we solve $n_0(\mu_0,T)=n$ for $\mu_0$ and evaluate the two exchange contributions to $b(\mu_0,T)$ as in Sec.~\ref{sec:1d}.
We vary $k_{\rm F}/k_{\rm G}$ to study the range of the interaction relative to the mean interparticle spacing.

\begin{table*}[tb]\centering
\caption{\label{tab:3d}One-fermion and pair exchange contributions to $b$ in three dimensions.
We give $4J_{13}$, $-3J_{22}$, and $b$ in units of $k_{\rm u}^{15}/[(2\pi)^{15}E_{\rm u}^3]$, where $E_{\rm u}=k_{\rm u}^2/(2m)$.
For the gas, $\tilde T=T/E_{\rm u}$ and $\tilde\mu=\mu/E_{\rm u}$.
We fix the normal-state density in the first four rows.
In the fifth row, we specify $\tilde\mu$ independently and retain the same reference momentum $k_{\rm F}$.
The three points for symmetric nuclear matter lie on the Thouless line.}
\begin{ruledtabular}
\begin{tabular}{lrrrl}
Parameters & $4J_{13}$ & $-3J_{22}$ & $b$ & Signs $(J_{13},b)$\\
\hline
\multicolumn{5}{l}{Four-component Fermi gas ($k_{\rm u}=k_{\rm F}$)}\\
$k_{\rm F}/k_{\rm G}=2$, $\tilde T=0.05$ & $+0.00038$ & $-0.00019$ & $+0.00019$ & $(+,+)$\\
$k_{\rm F}/k_{\rm G}=1$, $\tilde T=0.05$ & $+1.72$ & $-3.77$ & $-2.05$ & $(+,-)$\\
$k_{\rm F}/k_{\rm G}=0.5$, $\tilde T=0.05$ & $-7046$ & $-4571$ & $-11617$ & $(-,-)$\\
$k_{\rm F}/k_{\rm G}=0.5$, $\tilde T=1.0$ & $+66$ & $-1369$ & $-1303$ & $(+,-)$\\
$k_{\rm F}/k_{\rm G}=0.5$, $\tilde T=0.1$, $\tilde\mu=-1$ & $+3220$ & $-1560$ & $+1660$ & $(+,+)$\\
\hline
\multicolumn{5}{l}{Symmetric nuclear matter ($k_{\rm u}=0.5$~fm$^{-1}$)}\\
$\mu=-6.5$~MeV, $T=2.56$~MeV & $+333$ & $-202$ & $+131$ & $(+,+)$\\
$\mu=-2.0$~MeV, $T=3.79$~MeV & $+109$ & $-285$ & $-176$ & $(+,-)$\\
$\mu=4.63$~MeV, $T=0.25$~MeV & $-1240$ & $-1100$ & $-2340$ & $(-,-)$\\
\end{tabular}
\end{ruledtabular}
\end{table*}

To compare the two exchange contributions, we introduce the ratio $r=4J_{13}/(3J_{22})$.
Since $J_{22}>0$ for the Gaussian form factor, we have
\begin{align}
  b=3J_{22}(r-1).\label{eq:ratio}
\end{align}
Thus $r<1$ corresponds to $b<0$.
In particular, for $0<r<1$, the one-fermion exchange contribution is positive, but pair exchange makes $b$ negative.

Figure~\ref{fig:3d}(a) shows $r$ as a function of $\tilde T$ for six values of $k_{\rm F}/k_{\rm G}$ between $0.25$ and $1$.
We find $r<1$ at all the temperatures shown.
For $k_{\rm F}/k_{\rm G}=1$, we obtain $0<r<1$ throughout the temperature range.
At $\tilde T=1$, this inequality holds for all six ranges.
At $k_{\rm F}/k_{\rm G}=0.5$ and $\tilde T=1$, for example, $4J_{13}=66$ and $-3J_{22}=-1369$ (Table~\ref{tab:3d}).

At $\tilde T=0.05$, increasing $k_{\rm F}/k_{\rm G}$ from $1$ to $2$ at fixed density raises $r$ from $0.457$ to $1.96$.
One-fermion exchange then dominates and $b$ becomes positive (Table~\ref{tab:3d}).
For this longer-range interaction, $r$ falls to $0.679$ at $\tilde T=0.8$, where pair exchange again makes $b$ negative.

We next vary $\mu$ at $\tilde T=0.1$ and $k_{\rm F}/k_{\rm G}=0.5$, using a fixed reference momentum $k_{\rm F}$.
As $\tilde\mu$ increases from $-0.05$ to $-0.02$, $r$ decreases from $1.10$ to $0.888$.
Thus $b$ changes sign while $J_{13}$ is positive at both points.
Pair exchange can therefore make $b$ negative even in the absence of a free-gas Fermi surface.

\subsection{Symmetric nuclear matter}\label{sec:nuclear}

\begin{figure*}[tb]\centering
\includegraphics[width=\textwidth]{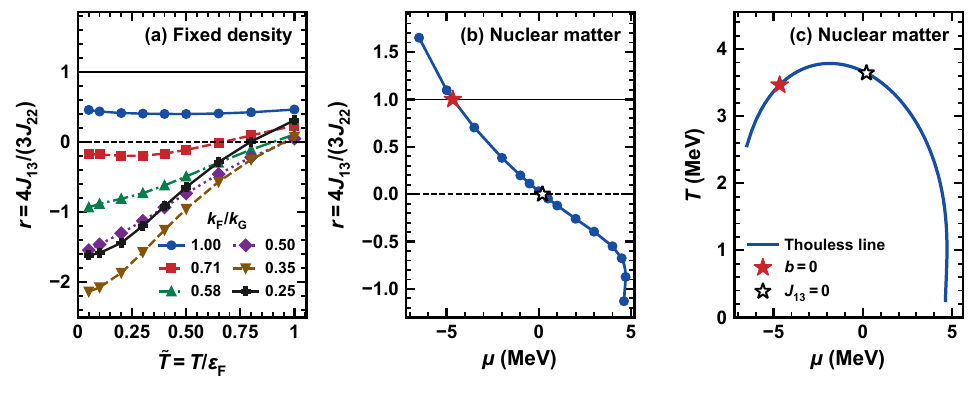}
\caption{\label{fig:3d}Exchange contributions and the Thouless line for the Gaussian interaction of Eq.~\eqref{eq:phi3d}.
(a)~Ratio $r=4J_{13}/(3J_{22})$ as a function of $\tilde T$ at fixed normal-state density for six interaction ranges.
(b)~The same ratio along the Thouless line for symmetric nuclear matter.
In (a) and (b), the solid and dashed horizontal lines correspond to $b=0$ and $J_{13}=0$, respectively.
(c)~Thouless line $a(\mu,T)=0$ for symmetric nuclear matter.
In (b) and (c), the filled and open stars mark $b=0$ and $J_{13}=0$, respectively.
In (c), the part of the Thouless line to the right of the filled star has $b<0$ and is the normal spinodal.
AI tools assisted with the Matplotlib code for the curves and markers.}
\end{figure*}

For symmetric nuclear matter, we use the free dispersion with $m=(m_p+m_n)/2=938.919$~MeV and the conversion $1~\mathrm{fm}^{-1}=197.327$~MeV~\cite{Mohr2025Rev.Mod.Phys.97.025002}.
We fit the strength $\lambda$ and Gaussian width $k_{\rm G}$ to the binding energy $B_4=28.3$~MeV~\cite{Wang2021Chin.Phys.C45.030003} and the root-mean-square point-matter radius $r_\alpha=1.45$~fm~\cite{Roepke2014Phys.Rev.C90.034304} of the $\alpha$ particle in vacuum.
For a given $k_{\rm G}$, we fix $\lambda$ through the vacuum bound-state condition $1/\lambda=I_4(-B_4/4,0)$.
For the separable interaction in Eq.~\eqref{eq:H}, the Schr\"odinger equation gives the momentum-space wave function of the $\alpha$ particle at rest in vacuum,
\begin{align}
  \Psi_\alpha(\bm k_1,\dots,\bm k_4)
  &= C_\alpha\,\frac{\phi(\bm k_1,\dots,\bm k_4)}
    {\sum_i k_i^2+2mB_4},\label{eq:alphaPsi}
\end{align}
where $\bm k_4=-(\bm k_1+\bm k_2+\bm k_3)$. The normalization constant is given by
\begin{align}
  C_\alpha &=
  \left[\sum_{\bm k_1,\bm k_2,\bm k_3}
  \frac{|\phi|^2}{(\sum_i k_i^2+2mB_4)^2}\right]^{-1/2}.\label{eq:alphaNorm}
\end{align}
Using $\Psi_\alpha$, we calculate the mean-square distances of the four nucleons from their center of mass $\bm R$.
Imposing $[\tfrac14\sum_{i=1}^4\langle(\bm r_i-\bm R)^2\rangle]^{1/2}=r_\alpha$, we obtain $k_{\rm G}=0.858$~fm$^{-1}$.

With both parameters fixed, the Thouless criterion $a(\mu,T)=0$ reduces to $I_4(\mu,T)=I_4(-B_4/4,0)$.
We solve this equation to obtain the Thouless line in Fig.~\ref{fig:3d}(c).
The temperature reaches its maximum of $T\simeq3.79$~MeV at $\mu\simeq-1.86$~MeV.
We refer to the part of the line on the larger-$\mu$ side of this maximum as the descending branch.

We evaluate $b(\mu,T)$ along this line and show the ratio $r$ of the two exchange contributions in Fig.~\ref{fig:3d}(b).
With one-fermion exchange alone, we locate the zero of the quartic coefficient by solving $a(\mu,T)=0$ and $J_{13}(\mu,T)=0$ simultaneously.
We obtain $(\mu,T)\simeq(0.20,3.64)$~MeV, marked by the open star on the descending branch.
Including pair exchange changes the second condition to $b(\mu,T)=0$, or equivalently $r=1$.
The two equations then give $(\mu,T)\simeq(-4.66,3.47)$~MeV, marked by the filled star.
Thus, as $\mu$ increases from the dilute limit, $b$ becomes negative before $T$ reaches its maximum.
Near this maximum, at $\mu=-2.0$~MeV, we obtain $4J_{13}=109$ and $-3J_{22}=-285$ in the units of Table~\ref{tab:3d}.
Pair exchange therefore makes $b$ negative even at $\mu<0$, where there is no free-gas Fermi surface.
Along the descending branch, $r$ falls from $-0.27$ at $T=3.25$~MeV to $-1.13$ at $0.25$~MeV, even as $\mu$ turns back slightly below $T\simeq1$~MeV.

To the left of the filled star in Fig.~\ref{fig:3d}(c), $b>0$ allows a continuous onset of quartet condensation.
To its right, $b$ remains negative through the temperature maximum and along the descending branch down to $T=0.25$~MeV, the lowest temperature studied.
This part of the Thouless line is therefore the normal spinodal.
The condensate therefore disappears discontinuously at the high-density boundary, where the two phases have equal grand potentials and the normal phase is locally stable ($a>0$).
The zero of $b$ is a tricritical point if $c>0$ there and no competing minimum at finite $D$ preempts it.

\begin{figure}[tb]\centering
\includegraphics[width=\columnwidth]{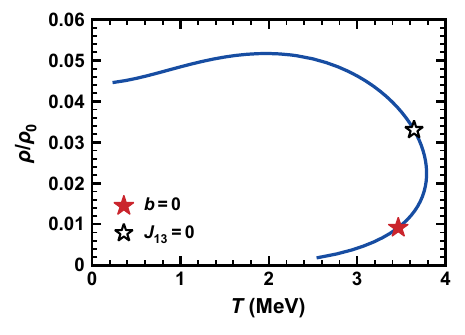}
\caption{\label{fig:density}Normal-state nucleon density in symmetric nuclear matter calculated from Eq.~\eqref{eq:rhoNuclear} along the Thouless line in Fig.~\ref{fig:3d}(c).
The upper branch here corresponds to the descending branch in the $(\mu,T)$ plane.
The filled and open stars mark $b=0$ and $J_{13}=0$, respectively.
AI tools assisted with the Matplotlib code for this plot.}
\end{figure}

Figure~\ref{fig:density} shows the normal-state nucleon density $\rho$ as a function of $T$ along the Thouless line.
In Fig.~\ref{fig:3d}(a), we fixed the density. Here we calculate $\rho=n_0(\mu,T)$ for each point $(\mu,T)$ in Fig.~\ref{fig:3d}(c).
At finite temperature, the free-gas number equation reads
\begin{align}
  \rho&=4\int\frac{\rmd^3 k}{(2\pi)^3}
  \frac{1}{e^{(k^2/2m-\mu)/T}+1}.\label{eq:rhoNuclear}
\end{align}
The factor of four accounts for the spin and isospin degeneracy.
We express $\rho$ in units of the nuclear saturation density $\rho_0=0.16$~fm$^{-3}$.
At the zero of $b$, we find $\rho\simeq0.0092\rho_0$.

On the upper branch in Fig.~\ref{fig:density}, we obtain $\rho\simeq0.045\rho_0$ at $T=0.25$~MeV, corresponding to $k_{\rm F}/k_{\rm G}\simeq0.55$.
As $T$ increases, $\rho$ rises to a maximum of about $0.052\rho_0$ near $T=2$~MeV and then falls to $0.022\rho_0$ where the two branches meet.
At low temperatures, $\mu$ varies little along this branch, and thermal broadening of the Fermi distribution increases $\rho$ because the three-dimensional density of states grows with energy.
Above $T\simeq2$~MeV, $\mu$ decreases rapidly enough to reverse this trend.
A similar nonmonotonic dependence of the density on temperature can be seen in Fig.~2(b) of Ref.~\cite{Sogo2009Phys.Rev.C79.051301}.

\begin{table*}[tb]
\caption{Dependence of the quartet Thouless line in symmetric nuclear matter on the assumed point-matter radius $r_\alpha$.
The binding energy is fixed at $B_4=28.3$~MeV.
Columns three through five give $(\mu,T)$ in MeV at the zero of $b$, the temperature maximum, and the zero of $J_{13}$, respectively.
The last two columns give $r=4J_{13}/(3J_{22})$ at the maximum and at $T=0.25$~MeV on the descending branch.}
\label{tab:radius}
\begin{ruledtabular}
\begin{tabular}{ccccccc}
$r_\alpha$ (fm) & $k_{\rm G}$ (fm$^{-1}$) & $b=0$ & $T=T_{\max}$ & $J_{13}=0$ & $r(T_{\max})$ & $r(0.25~{\rm MeV})$\\
\hline
$1.30$ & $0.972$ & $(-4.648,3.631)$ & $(-1.55,4.01)$ & $(0.09,3.93)$ & $0.295$ & $-1.409$\\
$1.45$ & $0.858$ & $(-4.664,3.466)$ & $(-1.86,3.79)$ & $(0.20,3.64)$ & $0.355$ & $-1.130$\\
$1.676$ & $0.727$ & $(-4.660,3.270)$ & $(-2.20,3.52)$ & $(0.59,3.25)$ & $0.436$ & $-0.747$\\
\end{tabular}
\end{ruledtabular}
\end{table*}

To examine how the range of the interaction affects the sign of $b$, we repeat the calculation for two trial point-matter radii in addition to $r_\alpha=1.45$~fm.
We take $1.30$~fm for a more compact quartet and use the charge radius of $1.676$~fm extracted from electron scattering~\cite{Sick1982Phys.Lett.B116.212} only as a reference for the upper value.
For each radius, we refit $\lambda$ and $k_{\rm G}$ at fixed $B_4$ and locate the zeros of $b$ and $J_{13}$ on the resulting Thouless line.
For both zeros, the values of $\mu$ and $T$ obtained on the two finest grids differ by less than $0.001$~MeV.

As shown in Table~\ref{tab:radius}, increasing $r_\alpha$ from $1.30$ to $1.676$~fm lowers the maximum temperature from $4.01$ to $3.52$~MeV.
The chemical potential at the zero of $b$ changes by less than $0.02$~MeV among the three fits.
In all three cases, $b$ changes sign before the temperature maximum, whereas $J_{13}$ changes sign only on the descending branch.
At the maximum, $0<r<1$, so pair exchange reverses the sign of the quartic coefficient for all three radii.
We find $b<0$ along each descending branch down to $T=0.25$~MeV.
At this temperature, the normal-state densities for the two trial radii are $0.054\rho_0$ and $0.035\rho_0$, respectively.

We have considered only the instability toward uniform quartet condensation.
The Thouless criterion locates a quartet pole at energy $4\mu$, whereas determining the Mott line requires following this pole to the continuum threshold~\cite{Roepke1998Phys.Rev.Lett.80.3177--3180,Typel2010Phys.Rev.C81.015803}.
Since Eq.~\eqref{eq:rhoNuclear} neglects quartet correlations, the temperature obtained in the dilute limit characterizes quartet formation.
To determine the Bose condensation temperature of an $\alpha$ gas, one must also include quartets with finite momentum in the number equation~\cite{Nozieres1985J.LowTemp.Phys.59.195--211}.
These extensions and the competition with liquid--gas separation~\cite{Typel2010Phys.Rev.C81.015803} and nucleon pairing are beyond the scope of this work.

\section{Density discontinuity}\label{sec:jump}

The first-order coexistence line consists of the points $(\mu,T)$ at which the grand potential $\Omega(\mu,T,D)$ has two degenerate global minima, one at $D=0$ and the other at $D=D_1>0$.
The densities of the normal and condensed phases at the same $\mu$ and $T$ are
\begin{align}
  n_{\rm n}&=-(\partial_\mu\Omega)(\mu,T,0)=n_0(\mu,T),\label{eq:nn}\\*
  n_{\rm c}&=-(\partial_\mu\Omega)(\mu,T,D_1).\label{eq:nc}
\end{align}
At fixed $T$, the two Helmholtz free energy density curves share a common tangent at $n_{\rm n}$ and $n_{\rm c}$.
By Eq.~\eqref{eq:F}, its slope is the common chemical potential $\mu$ and its intercept is the common grand potential density.

To determine which phase is denser, we consider the dependence of $\Omega$ on $\mu$ at fixed $T$ and $D$.
From Eq.~\eqref{eq:Omega}, we obtain
\begin{align}
  \left(\frac{\partial^2\Omega}{\partial\mu^2}\right)_{T,D}=-\int_0^\beta\!\rmd\tau\,\bigl\langle\delta N(\tau)\,\delta N(0)\bigr\rangle\le0,\label{eq:concavity}
\end{align}
where $\delta N=N-\langle N\rangle$ and the average is taken for the given quartet field.
The imaginary-time integral is required because $N$ does not commute with the quartet source.
Minimizing over $D$ preserves the concavity of $\Omega$ in $\mu$.
Consequently, the equilibrium density cannot decrease as $\mu$ increases.
If the condensate disappears with increasing $\mu$ at fixed $T$, we have $n_{\rm n}\geq n_{\rm c}$, with strict inequality when the slopes of the two grand potentials differ.

For each phase $i={\rm n},{\rm c}$, let $\Omega_i(\mu,T)$ denote the grand potential at the corresponding minimum and $s_i=-(\partial\Omega_i/\partial T)_\mu$ the entropy density.
Along the coexistence line, $\Omega_{\rm n}=\Omega_{\rm c}$.
Differentiating this equality and using $\rmd\Omega_i=-n_i\,\rmd\mu-s_i\,\rmd T$, we obtain the Clausius--Clapeyron relation~\cite{LandauLifshitz1980,Halasz1998Phys.Rev.D58.096007}
\begin{align}
  (n_{\rm c}-n_{\rm n})\,\rmd\mu+(s_{\rm c}-s_{\rm n})\,\rmd T=0.\label{eq:clapeyron}
\end{align}
At a smooth maximum of the coexistence temperature as a function of $\mu$, $\rmd T/\rmd\mu=0$, so the two densities coincide even if the entropies differ.
The temperature maximum in Fig.~\ref{fig:3d}(c) lies on the normal spinodal and does not determine the location of such a maximum on the coexistence line.

Near a tricritical point, we retain terms through $D^3$ in Eq.~\eqref{eq:landau} to estimate the density jump.
We evaluate $a$, $b$, and $c$ at the same point $(\mu,T)$ on the first-order coexistence line, where $b<0$ and $c>0$.
The conditions $\Omega(\mu,T,D_1)=\Omega(\mu,T,0)$ and $(\partial_D\Omega)(\mu,T,D_1)=0$ give, respectively,
\begin{align}
  a+\frac{b}{2}D_1+\frac{c}{3}D_1^2&=0,\label{eq:degenerate}\\*
  a+bD_1+cD_1^2&=0.\label{eq:condensed}
\end{align}
Solving these equations, we obtain $D_1=-3b/(4c)$ and $a=3b^2/(16c)>0$ at coexistence.
With these values, the expansion in Eq.~\eqref{eq:landau} truncated at order $D^3$ takes the form
\begin{align}
  \Omega(\mu,T,D)-\Omega(\mu,T,0)
  &=\frac{c}{3}D(D-D_1)^2.\label{eq:coexistenceFactor}
\end{align}
Since $c>0$ and $D=|\Delta|^2\geq0$, the right-hand side is nonnegative and vanishes only at $D=0$ and $D=D_1$.
The normal and condensed phases thus correspond to two degenerate global minima of $\Omega$.

Since the condensed phase is stationary with respect to $D$, the implicit $\mu$ dependence of $D_1$ does not contribute to $n_{\rm c}$.
The leading term in $n_{\rm c}-n_{\rm n}$ is therefore $-(\partial_\mu a)(\mu,T)D_1$.
Using Eq.~\eqref{eq:a}, we find
\begin{align}
\label{eq:dn}
  n_{\rm c}-n_{\rm n} = (\partial_\mu I_4)(\mu,T)D_1 + O(b^2).
\end{align}
Here we differentiate $I_4$ with respect to $\mu$ at fixed $T$ and evaluate the derivative at coexistence.
The jump is thus linear in $|b|$ if this derivative is nonzero at the tricritical point.

Farther from the tricritical point, we need $\Omega$ at finite $D$ to calculate the density jump.
Summing one-fermion and pair exchanges separately recovers $b$ but misses mixed exchanges at order $D^3$.
At sixth order, for example, the four fermions from one quartet vertex can propagate to three annihilation vertices in a $2+1+1$ partition.
Omitting mixed exchanges can reverse the sign of $c$ (Appendix~\ref{app:ed}).
We leave the coexistence line and density jump in this regime for future work.

\section{Summary and perspectives}\label{sec:summary}

We have studied the order of the transition from a uniform quartet condensate to the normal phase within the static Hubbard--Stratonovich mean-field approximation.
For a permutation-symmetric quartet vertex, one-fermion and pair exchange give the quartic coefficient $b=4J_{13}-3J_{22}$.
Exact diagonalization of few-level Hamiltonians confirms the exchange factors.
With full Pauli blocking, our previous gap equation~\cite{Guo2026Phys.Rev.C114.034304} reproduces the Thouless criterion $a=0$ but includes only one of the four one-fermion exchange terms at fourth order.

In the one-dimensional four-component Fermi gas, the grand-canonical coefficient $b(\mu_0,T)$ is negative at all points in Table~\ref{tab:1d}.
At lower densities, changing the cutoff can reverse the sign of $b$ even at fixed $\mu$ and $T$.
In the three-dimensional gas, the sign depends on the interaction range and temperature.
In both gases, pair exchange can make $b$ negative even when the total one-fermion contribution is positive.
It would be interesting to examine how a two-body attraction~\cite{Tsuruta2014J.Phys.Soc.Jpn.83.094603} modifies this competition.

For symmetric nuclear matter, we fitted the interaction to the $\alpha$ particle's binding energy and point-matter radius in vacuum.
For $r_\alpha=1.45$~fm, the one-fermion contribution vanishes on the Thouless line at $(\mu,T)\simeq(0.20,3.64)$~MeV.
Including pair exchange shifts the zero of $b$ to $(-4.66,3.47)$~MeV.
For all three radii, the zero of $b$ lies near $\mu=-4.66$~MeV on the rising part of the Thouless line, and $b$ remains negative from the temperature maximum down to $T=0.25$~MeV on the descending branch.
The segment with $b<0$ is the normal spinodal.
As $\mu$ increases at fixed $T$, the condensate disappears in a first-order transition when the minima of $\Omega$ at $D=0$ and $D>0$ become degenerate.
At coexistence, the normal phase remains locally stable ($a>0$).
If the density jumps, the normal phase is denser.

To test whether the zero of $b$ marks a tricritical point in symmetric nuclear matter, we could first calculate the sixth-order coefficient $c$ at this point.
Of particular interest are mixed exchanges, which change $c$ from negative to positive in our few-level model.
Calculating $\Omega$ at finite $D$ would then allow us to search for competing minima, trace the coexistence line, and evaluate the density jump.
It would also be interesting to study how nucleon mean fields shift the Thouless line and how finite-momentum quartets contribute to the density along it~\cite{Nozieres1985J.LowTemp.Phys.59.195--211,Typel2010Phys.Rev.C81.015803}.

\begin{acknowledgments}
Y.G. is supported by the RIKEN Special Postdoctoral Researchers Program.

The author also used GPT-6.2 and Claude Opus 5.5 to review the literature, draft and edit the manuscript, and prepare the figures.
The author directed these tasks, reviewed the proposed revisions and numerical checks, and takes responsibility for the scientific content of this paper.
\end{acknowledgments}

\appendix
\section{Pair-exchange integral}\label{app:pair}

For a partition $p=(s_1s_2)(s_3s_4)$, the two pairs have total momenta $\bm P$ and $-\bm P$, relative momenta $\bm q$ and $\bm r$, and opposite Matsubara frequencies.
We write the free single-particle Green's function as $G_s^0(z)=(z-\xi_s)^{-1}$, where $\xi_s$ and $f_s$ are evaluated at $\bm k_s$.
Summing over the internal fermionic frequency of each pair, we obtain
\begin{align}
  &g_{\bm q}(i\Omega_m)\nonumber\\*
  &\quad=T\sum_n G_{s_1}^0(i\omega_n)G_{s_2}^0(i\Omega_m-i\omega_n)\nonumber\\*
  &\quad=\frac{1-f_{s_1}-f_{s_2}}{\xi_{s_1}+\xi_{s_2}-i\Omega_m},\label{eq:g}\\
  &\bar h_{\bm r}(i\Omega_m)\nonumber\\*
  &\quad=T\sum_n G_{s_3}^0(i\omega_n)G_{s_4}^0(-i\Omega_m-i\omega_n)\nonumber\\*
  &\quad=\frac{1-f_{s_3}-f_{s_4}}{\xi_{s_3}+\xi_{s_4}+i\Omega_m}.\label{eq:hbar}
\end{align}

In Eq.~\eqref{eq:g}, we have used $f(i\Omega_m-\xi_{s_2})=1-f_{s_2}$ since $e^{i\beta\Omega_m}=1$.
The momentum of each fermion is conserved during free propagation, so both the total and relative momenta of each pair are conserved.
At fixed $\bm P$, the pair propagators $g$ and $\bar h$ are therefore diagonal in $\bm q$ and $\bm r$, respectively.
We write the form factor as a matrix $\Phi_{\bm q\bm r}=\phi(\bm P,\bm q,\bm r)$.
Following the loop in Fig.~\ref{fig:wick}(b) gives two factors of $M=g\Phi\bar h\Phi^\dagger$ and a trace over $\bm q$,
\begin{align}
  J_{22}^{(p)}=T\sum_{m,\bm P}\operatorname{Tr}(M^2).\label{eq:pairtrace}
\end{align}
At each $\bm P$ and $i\Omega_m$, the matrix elements are
\begin{align}
  M_{\bm q\bm q'}=g_{\bm q}\sum_{\bm r}
     \Phi_{\bm q\bm r}\bar h_{\bm r}\Phi_{\bm q'\bm r}^*.\label{eq:pairmatrix}
\end{align}
The trace then reads
\begin{align}
  \operatorname{Tr}(M^2)
    &=\sum_{\bm q,\bm q'}M_{\bm q\bm q'}M_{\bm q'\bm q}\nonumber\\*
    &=\sum_{\bm q,\bm q',\bm r,\bm r'}
       g_{\bm q}g_{\bm q'}\bar h_{\bm r}\bar h_{\bm r'}\nonumber\\*
    &\quad\times\Phi_{\bm q\bm r}\Phi_{\bm q'\bm r}^*
       \Phi_{\bm q'\bm r'}\Phi_{\bm q\bm r'}^*.\label{eq:pairexpanded}
\end{align}
The four form factors correspond to $Q_1$, $Q_3^\dagger$, $Q_2$, and $Q_4^\dagger$ in Fig.~\ref{fig:wick}(b), respectively.
Thus $\bm q$ enters with $\bm r$ at $Q_1$ and with $\bm r'$ at $Q_4^\dagger$.
We retain the full product in Eq.~\eqref{eq:pairexpanded} for the one-dimensional cutoff.

For the Gaussian form factor in Eq.~\eqref{eq:phi3d}, $\Phi_{\bm q\bm r}=w(\bm P)\chi(\bm q)\chi(\bm r)$ has rank one.
The four sums in Eq.~\eqref{eq:pairexpanded} factorize, giving
\begin{align}
  &\operatorname{Tr}(M^2)=|w(\bm P)|^4
    \left[\sum_{\bm q}|\chi(\bm q)|^2g_{\bm q}\right]^2\nonumber\\*
  &\qquad\qquad\times
    \left[\sum_{\bm r}|\chi(\bm r)|^2\bar h_{\bm r}\right]^2\nonumber\\*
  &\quad=|w(\bm P)|^4\,|B(\bm P,i\Omega_m)|^4,\label{eq:pairgaussian}
\end{align}
where the two sums are $B(\bm P,i\Omega_m)$ and its complex conjugate for the free dispersion.
Substitution into Eq.~\eqref{eq:pairtrace} gives Eq.~\eqref{eq:J22}.
Replacing $\operatorname{Tr}(M^2)$ by $\operatorname{Tr}M$ in Eq.~\eqref{eq:pairtrace} gives the pair representation of $I_4$.

\section{Exact diagonalization}\label{app:ed}

We test Eq.~\eqref{eq:bgen} by exact diagonalization of few-level Hamiltonians with three quartet vertices.
At fixed $\mu$ and $T$, we use the eigenvalues of $K_0+\Delta Q^\dagger+\Delta^*Q$ to evaluate the trace in Eq.~\eqref{eq:Omega} and perform a least-squares fit,
\begin{align}
  \Omega(D)-\Omega_0-\frac{D}{\lambda}
  \simeq \sum_{j=1}^{4}u_jD^j,\label{eq:edfit}
\end{align}
where $D=|\Delta|^2$.
We use six field strengths $|\Delta|=j\Delta_{\max}/6$ ($j=1,\ldots,6$) and obtain $b_{\rm ED}=2u_2$.

For identical spectra of the four species, we consider two permutation-symmetric vertices,
\begin{align}
  Q^{(\mathrm{I})} &= q_4q_3q_2q_1,\qquad
  q_s=\sum_{i=1}^{L}\phi_i c_{s,i},\label{eq:edproduct}\\*
  Q^{(\mathrm{II})} &= \sum_{i=1}^{L}w_i c_{4,i}c_{3,i}c_{2,i}c_{1,i},\label{eq:edorbital}
\end{align}
where $i$ labels the $L$ orbitals available to each species.
In Eq.~\eqref{eq:edproduct}, the four fermions can occupy the orbitals independently, whereas Eq.~\eqref{eq:edorbital} restricts them to the same orbital.
We vary the single-particle energies $\xi_i$, the weights $\phi_i$ or $w_i$, and the temperature $T$.
For $Q^{(\mathrm{I})}$, we use six parameter sets with $L=2$.
For $Q^{(\mathrm{II})}$, we use four sets with $L=2$ and one with $L=3$.

For each vertex, we fit $b_{\rm ED}=C_{13}J_{13}+C_{22}J_{22}$ across the parameter sets with both coefficients free.
As shown in Table~\ref{tab:edfit}, both vertices reproduce the coefficients in Eq.~\eqref{eq:bsym} to four decimal places for $\Delta_{\max}=0.030$ and $0.015$.

\begin{table}[t]\centering
\caption{\label{tab:edfit}Fitted exchange coefficients for the two vertices. The maximum field strength $\Delta_{\max}$ used in Eq.~\eqref{eq:edfit} is given in model energy units.}
\setlength{\tabcolsep}{3pt}
\begin{ruledtabular}
\begin{tabular}{ccccc}
 & \multicolumn{2}{c}{$Q^{(\mathrm{I})}$} & \multicolumn{2}{c}{$Q^{(\mathrm{II})}$}\\
\cline{2-3}\cline{4-5}
$\Delta_{\max}$ & $C_{13}$ & $C_{22}$ & $C_{13}$ & $C_{22}$\\
\hline
$0.120$ & $4.014708$ & $-3.004090$ & $4.000016$ & $-3.000008$\\
$0.060$ & $3.999637$ & $-2.999907$ & $4.000000$ & $-3.000000$\\
$0.030$ & $3.999992$ & $-2.999998$ & $4.000007$ & $-3.000003$\\
$0.015$ & $4.000003$ & $-3.000001$ & $4.000005$ & $-3.000002$\\
\end{tabular}
\end{ruledtabular}
\end{table}

We also test Eq.~\eqref{eq:bgen} without permutation symmetry using species-dependent energies and a third vertex,
\begin{align}
  Q^{(\mathrm{III})}
  &=\sum_{k_1+k_2+k_3+k_4=0}
     \phi_{k_1 k_2 k_3 k_4}\nonumber\\*
  &\quad\times c_{4,k_4}c_{3,k_3}c_{2,k_2}c_{1,k_1},\label{eq:edrandom}
\end{align}
where each $k_i$ belongs to $\{-1,0,1\}$.
We draw the 19 amplitudes independently from a uniform distribution on $[0.3,1.2]$.
For each realization, we hold the amplitudes fixed and repeat the fit in Eq.~\eqref{eq:edfit} for the four values of $\Delta_{\max}$ in Table~\ref{tab:edfit}.
We independently calculate $b$ from the four $J_{13}^{(s)}$ and three $J_{22}^{(p)}$ in Eq.~\eqref{eq:bgen}.

\begin{table}[t]\centering
\caption{\label{tab:edrandom}Quartic coefficients for four realizations of $Q^{(\mathrm{III})}$. We obtain $b$ from Eq.~\eqref{eq:bgen} and $b_{\rm ED}$ from Eq.~\eqref{eq:edfit}. The relative difference is $\delta=|b_{\rm ED}-b|/|b|$.}
\setlength{\tabcolsep}{2pt}
\begin{ruledtabular}
\begin{tabular}{rrrrrrr}
 & & & \multicolumn{2}{c}{$\Delta_{\max}=0.120$} & \multicolumn{2}{c}{$\Delta_{\max}=0.030$}\\
\cline{4-5}\cline{6-7}
$\mu$ & $T$ & \multicolumn{1}{c}{$b$} & \multicolumn{1}{c}{$b_{\rm ED}$} & $10^8\delta$ & \multicolumn{1}{c}{$b_{\rm ED}$} & $10^8\delta$\\
\hline
$0.2$ & $0.30$ & $-3.836995$ & $-3.837001$ & $168$ & $-3.836995$ & $1.00$\\
$0.5$ & $0.25$ & $-8.982699$ & $-8.982671$ & $316$ & $-8.982699$ & $0.585$\\
$-0.1$ & $0.40$ & $-1.261445$ & $-1.261446$ & $77.8$ & $-1.261445$ & $3.79$\\
$0.8$ & $0.30$ & $-8.223627$ & $-8.223652$ & $299$ & $-8.223627$ & $0.195$\\
\end{tabular}
\end{ruledtabular}
\end{table}

Table~\ref{tab:edrandom} compares $b_{\rm ED}$ with $b$ for two fit intervals.
The largest relative difference among the four realizations is $6.2\times10^{-8}$ at $\Delta_{\max}=0.060$, $3.8\times10^{-8}$ at $0.030$, and $2.8\times10^{-7}$ at $0.015$.

To illustrate the effect of mixed exchanges at sixth order, we take $Q^{(\mathrm{II})}$ with $L=2$, $(\xi_1,\xi_2)=(-0.3,0.4)$, $w_1=w_2=1$, and $T=0.25$.
The fit in Eq.~\eqref{eq:edfit} gives $u_3=c/3\simeq0.1276$ for both $\Delta_{\max}=0.120$ and $0.060$.
Summing repeated one-fermion and pair exchanges separately yields contributions of $-0.0083$ and $-0.2123$ to $u_3$, respectively.
Their sum, $-0.2206$, has the opposite sign to the result of exact diagonalization.

%

\end{document}